\documentclass[10pt,conference]{IEEEtran}

  \usepackage{fancyhdr}
  \usepackage[left=0.65in,right=0.65in,top=0.7in,bottom=0.98in]{geometry}
  \usepackage{cite}
  \usepackage{url}
  \usepackage{amsmath}
  \usepackage{tabularx}
  \usepackage{subfigure}
  \usepackage{amsmath}
  \usepackage{breqn}
  \usepackage{mathtools}
  \usepackage{comment}
  \usepackage{cuted}
  
\ifCLASSINFOpdf
  \usepackage{graphicx}
\else
\fi
\graphicspath{ {./figures/} }
\usepackage{subfigure}
\usepackage[font = footnotesize]{caption}
\usepackage{ifpdf}
\usepackage{graphicx}
\usepackage{amsmath}
\usepackage{pslatex}
\usepackage{xcolor}
\usepackage{textcomp}
\usepackage{placeins}
\usepackage{eqparbox}
\usepackage{url}
\usepackage{stfloats}
\usepackage{multicol}
\usepackage{lipsum}
\usepackage{float}
\usepackage{algorithmicx}
\usepackage{algpseudocode}
\usepackage[linesnumbered,ruled,vlined]{algorithm2e}
\usepackage{amsthm}
\usepackage{comment}
\usepackage{cite}
\usepackage{enumerate}
\usepackage{array}
\usepackage{balance}
\usepackage{color}
\usepackage{amssymb,amsmath}
\usepackage{xcolor}
\usepackage[protrusion=false]{microtype}

\DeclareFontFamily{U}{matha}{\hyphenchar\font45}
\DeclareFontShape{U}{matha}{m}{n}{
      <5> <6> <7> <8> <9> <10> gen * matha
      <10.95> matha10 <12> <14.4> <17.28> <20.74> <24.88> matha12
      }{}
\DeclareSymbolFont{matha}{U}{matha}{m}{n}

\DeclareMathSymbol{\Lt}{3}{matha}{"CE}
\DeclareMathSymbol{\Gt}{3}{matha}{"CF}

\begin{document}


\title{Measurement-Based Characterization of Receive Aperture, Spatial Densification, and Effective Dimensionality in Sub-THz Channels}

\author{
\IEEEauthorblockN{
Hossein Amininasab$^{1}$, Dmitri Moltchanov$^{1}$, Sergey Andreev$^{1}$,  Michele Polese$^{2}$, \\Mikko Valkama$^{1}$, and Josep M. Jornet$^{2}$}

\IEEEauthorblockA{
$^{1}$Department of Electrical Engineering, Tampere Wireless Research Center, Tampere University, Finland\\
$^{2}$Department of Electrical and Computer Engineering, Northeastern University, Boston, MA, USA\\Contact author's e-mail: hossein.amininasab@tuni.fi
}\vspace{-0mm}}



\maketitle

\begin{abstract}
Understanding the sub-THz propagation and channel characteristics is of fundamental importance when future networks evolve towards higher frequency bands. Receiver (Rx) selection and beam measurement planning face an important practical challenge: sampling additional receive locations increases measurement effort but may provide redundant directional power observations. This work characterizes the spatial consistency in directional power delay profiles (PDPs) measured indoors at 140~GHz and examines how receive aperture, sampling density, and Rx placement affect their collective redundancy. This redundancy is quantified using effective receive dimensionality, \(N_{\mathrm{eff}}\), defined as the effective number of correlation modes in measured directional PDPs. The analysis considers four receive geometries, each comprising a coarse configuration with 100~mm spacing and a matched multiresolution configuration that retains the coarse positions and adds samples at 10~mm and near-wavelength (2.5~mm) spacings. Our measurement-based results demonstrate that spatial differentiation primarily stems from power redistribution across directions. While expanding the receive aperture generally increases \(N_{\mathrm{eff}}\), densifying a fixed aperture produces geometry-dependent changes, with targeted sparse additions often outperforming uniform densification. These findings offer a practical directional PDP-based framework for informing Rx placement and sampling density in sub-THz channel sounding without requiring phase coherence. 
\end{abstract}


\section{Introduction}

The sub-THz frequency range (100--300~GHz) is of increasing interest for future wireless systems because of its large available bandwidth and potential for very high data rates~\cite{molisch2012wireless,han_2022_THz}. The short wavelength also enables many antenna elements to be accommodated within compact apertures. However, sampling receive locations more densely does not necessarily yield a proportional increase in statistically distinct channel observations because nearby receive locations may experience strongly correlated propagation conditions. This issue is especially relevant at sub-THz frequencies, where even small physical displacements may correspond to several wavelengths and highly directive beams increase sensitivity to spatial variation~\cite{serghiou2022terahertz,moltchanov20256g}.

Accurate evaluation of beam-based multi-antenna systems requires channel models that preserve spatial consistency across neighboring receiver (Rx) locations, including the angular and delay structure of multipath propagation~\cite{3gpp_los,cheng2020thz}. In our initial work~\cite{amininasab2026spatial}, an indoor measurement campaign was used to characterize pairwise spatial consistency of measured power delay profiles (PDP) and channel parameters over separations from near-wavelength to meter scales. This work examines the collective redundancy of multiple receive locations.

Antenna selection based on received power can be effective for diversity reception but can incur capacity losses in spatial multiplexing as power ranking does not account for correlation between complex channel responses~\cite{molisch2012wireless}. Related eigenvalue-based dimensionality measures characterize Gramian matrices of the complex channel~\cite{hamza2025edof}, while coherent virtual array measurements require stable phase relationships across sampled positions~\cite{lyu2025large}. Directional PDPs retain angular and delay structure beyond scalar received power, providing a basis for assessing collective spatial redundancy and effective dimensionality without phase coherence across Rx positions (see Section~\ref{subsec:effective_dimen_deffinitions} for further details). 

Using indoor measurement data at 140~GHz, the present work organizes measured Rx locations into matched coarse and multiresolution configurations to quantify how physical aperture expansion, local densification within a fixed aperture at 10~mm and near-wavelength (2.5~mm) spacings, and Rx placement affect effective receive dimensionality. Joint angle-delay responses, directional power distribution, and directional PDP shapes (see Section~\ref{subsec:spatial_correlation}) are analyzed separately to identify the dominant source of spatial differentiation. These results inform spatial sampling strategies and candidate receive layouts and provide a benchmark for assessing spatial redundancy in spatially consistent channel models. The analysis uses the angle-delay power structure of measured directional PDPs and does not infer coherent multiple-input multiple-output (MIMO) rank or capacity.


Building on the 140~GHz indoor measurement campaign, the main contributions of this work can be stated as follows:
\begin{itemize}

\item We analyze joint angle-delay responses, directional power distribution, and directional PDP shapes to distinguish spatial variation associated with angular-power redistribution from changes in delay-domain structure. 

\item We construct matched coarse and multiresolution receive configurations to quantify how finer spatial sampling (with 10~mm and near-wavelength (2.5~mm) spacings) within a fixed aperture affects effective receive dimensionality. 

\item We quantify and show how effective receive dimensionality depends on receive aperture, receive geometry, and Rx placement, including the contributions of individual locations and their subsets, to assess spatial redundancy and inform Rx placement and sampling strategies. 

\end{itemize}


The rest of the paper is organized as follows. Section~\ref{sec:related} reviews related work. Section~\ref{sec:meas} describes the measurement campaign and the construction of the multiresolution receive configurations. Section~\ref{sec:methodology} introduces the methodology while Section~\ref{sec:results} then presents and discusses the obtained measurement results and the involved insight. Finally, Section~\ref{sec:conclusion} concludes the paper.

\section{Related Work}\label{sec:related}

Spatial consistency of millimeter-wave and sub-THz channels has been studied extensively in the context of beam management and multi-antenna system design. Existing measurements have characterized the spatial evolution of large- and small-scale channel parameters, including shadow fading, delay spread, angular spread, K-factor, and behavior of multipath components (MPCs) \cite{han_2022_THz,ju_2021_140,chen_2023}. Using the same measurement campaign considered here, our previous work \cite{amininasab2026spatial} studied pairwise spatial consistency over Rx separations from near-wavelength to meter scales. The present work extends that analysis by examining the collective behavior and effective dimensionality of multiple measured Rx locations.

Virtual antenna arrays (VAAs) emulate a spatial antenna array by mechanically moving a single antenna to multiple positions and measuring the channel at each position. Li \emph{et al.}~\cite{li2022virtual} investigated VAAs with directional elements, accounting for antenna phase characteristics in the beamforming weights. Lyu \emph{et al.}~\cite{lyu2025large} developed VAA sounders with phase compensation for coherent indoor channel characterization in the W-band and at around 100 GHz, enabling high-resolution MPC estimation. In contrast, the present analysis uses directional PDPs and does not require phase coherence across the Rx positions.


Spatial correlation affects the eigenmode gains and capacity of coherent MIMO channels. Muharemovic \emph{et al.} \cite{muharemovic2008antenna} characterized antenna arrays through an eigenvalue-based measure of effective degrees of freedom (EDoF) and investigated antenna packing in the low-power regime. Wang \emph{et al.} \cite{wang2025edof} analyzed the effects of physical aperture and antenna count in near-field extremely large-scale MIMO (XL-MIMO). Hamza \emph{et al.} \cite{hamza2025edof} compared alternative EDoF metrics for characterizing near-field spatial multiplexing.

Effective dimensionality also provides a statistical description of measurement redundancy. Pirkl \emph{et al.} \cite{pirkl2012correlation} used the eigenvalues of a measurement correlation matrix to quantify the effective number of uncorrelated measurements in reverberation chambers. More generally, Del Giudice \cite{delgiudice2021effective} reviewed the same eigenvalue ratio within a general framework for the effective dimensionality of correlated data. 

Building on \cite{delgiudice2021effective}, the present work applies the participation ratio to correlation matrices derived from measured directional PDPs. We examine how receive aperture, spatial sampling density, and Rx placement affect this dimensionality, and whether spatial differentiation is associated primarily with redistribution of received power across directions or with changes in the delay profile within each direction.

\section{Measurement Campaign}\label{sec:meas}

In this section, we describe the 140~GHz measurement setup, measurement procedure, construction of the multiresolution receive configurations, and data processing.

\begin{figure}[t!]
    \centering
    \includegraphics[width=0.9\linewidth]{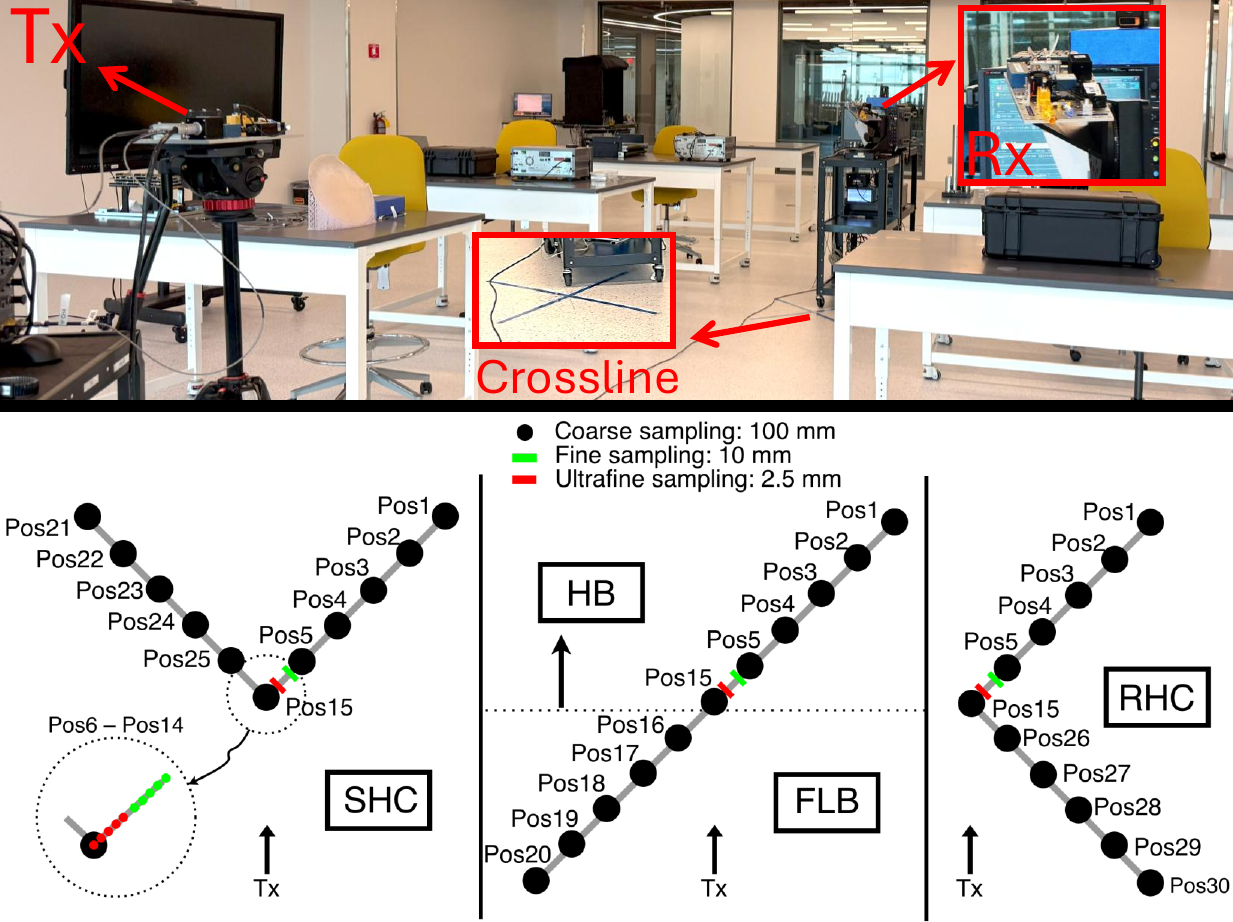}
    \caption{Measurement setup, environment, and measured Rx locations with coarse (100~mm) sampling and locally refined fine (10~mm) and ultrafine (2.5~mm) sampling near the center. The four configurations denoted by SHC, HB, FLB, and RHC and are defined in Section~\ref{subsec:virtualconfig} and Table~\ref{tab:receive_configurations}.}
    \label{fig:cross_shaped_trajectory}
    \vspace{-3mm}
\end{figure} 

\subsection{Measurement Setup}

The measurements were conducted using the Ultrabroadband Nanonetworking Laboratory's (UNLab) sub-THz channel sounder at Northeastern University described in detail in~\cite{sen2022terahertz} and previously used in our measurement campaign established for spatial consistency evaluation~\cite{amininasab2026spatial}. Fig.~\ref{fig:cross_shaped_trajectory} shows the setup operated at around 140~GHz with a 10~GHz sounding bandwidth and employed identical WR-6.5 VDI horn antennas at the transmitter (Tx) and Rx, each with 21~dBi gain and a 13$^\circ$ full 3-dB beamwidth. 

The sounding waveform was generated using an arbitrary waveform generator (AWG) and up-converted using VDI front-ends driven by Keysight signal generators. The sounding waveform consisted of an 8191-chip m-sequence header followed by three repetitions of a 4095-chip m-sequence, mapped to binary pulse-amplitude modulation (2-PAM) symbols at 5~GSym/s. At the Rx, the downconverted intermediate-frequency (IF) signal was sampled at 128~GSa/s by a digital storage oscilloscope (DSO), while the Rx antenna and front-end were mounted on a motorized rotary table for the azimuth and elevation sweeps. The Tx and Rx local oscillators were synchronized using a common 10~MHz reference.

\subsection{Measurement Geometry and Procedure}\label{subsec:desexp}

The measurements were conducted in an indoor laboratory environment ($20\times12\times3$~m$^3$), shown in Fig.~\ref{fig:cross_shaped_trajectory}, at Northeastern University. The Tx remained fixed while the Rx was moved on the cross-shaped trajectory described in~\cite{amininasab2026spatial}, with spatial sampling intervals of 100~mm, 10~mm, and near-wavelength spacing (2.5~mm). 

The Rx locations and the four spatial configurations considered in the present analysis are shown in Fig.~\ref{fig:cross_shaped_trajectory}. The initial Tx-Rx separation was approximately 5~m, and both antennas were mounted at a height of approximately 1.5~m. At each Rx location, the receive antenna was swept from $-100^\circ$ to $100^\circ$ in azimuth and from $-20^\circ$ to $20^\circ$ in elevation using $10^\circ$ increments, yielding 105 receive orientations. Ten waveform captures were recorded for each position and orientation.

\subsection{Construction of Multiresolution Receive Configurations}\label{subsec:virtualconfig}

The 30 measured Rx locations shown in Fig.~\ref{fig:cross_shaped_trajectory} comprise coarse positions with 100 mm spacing together with a locally refined region near the trajectory center at Position~15. Positions~6--10 provide additional samples with 10~mm spacing, while Positions~11--14 provide ultrafine samples with 2.5~mm spacing. Thus, the measurement trajectory contains coarse sampling together with locally refined fine and near wavelength ultrafine sampling within the same propagation environment.

To separate the effects of physical aperture, local densification, and receive geometry, four matched pairs of coarse and multiresolution configurations are formed, as shown in Table~\ref{tab:receive_configurations}. For geometry $g\in\{\mathrm{HB},\mathrm{FLB},\mathrm{SHC},\mathrm{RHC}\}$, the coarse and multiresolution location sets are denoted by $\mathcal{C}_g$ and $\mathcal{M}_g$, respectively. The half-branch (HB) follows the refined branch from Position~15 toward Position~1, the full linear branch (FLB) extends this branch through the center to Positions~16--20, the symmetric half-cross (SHC) combines it with Positions~21--25, and the right-side half-cross (RHC) combines it with Positions~26--30. In every pair, the multiresolution configuration adds the same nine dense positions, Positions~6--14, without changing the maximum aperture $A_{\max}$, defined as the maximum separation between any two Rx locations in the configuration. 

Together, these configurations enable the effects of physical aperture growth and local spatial densification at fixed aperture to be isolated and examined separately.

\subsection{Data Processing}\label{subsec:processing}

The received waveforms were correlated with a locally generated replica of the transmitted m-sequence to estimate the directional channel impulse responses (CIRs). The sequence header was used to align the ten repeated captures at each Rx position and orientation, after which the corresponding correlation responses were averaged to improve the effective SNR.
The directional PDP at position $m$ is then
\begin{align}
P_m(\tau,\phi,\theta)
=
\left|h_{\mathrm{avg}}(\tau,\phi,\theta;m)\right|^2,
\end{align}
where $\phi$ and $\theta$ denote the Rx azimuth and elevation directions.

The processed responses use an excess-delay axis, and a common 0--85~ns processing interval, corresponding to the maximum excess delay associated with first-order reflections in the considered indoor geometry. 
The resulting 105 directional PDPs at each Rx position form the input to the spatial analysis of Section~\ref{sec:methodology}.

\vspace{2mm}
\section{Spatial Analysis Methodology}\label{sec:methodology}

This section defines the quantities and metrics used to characterize spatial consistency and the collective dimensionality of the measured receive configurations. The analysis is based on the directional PDPs measured at each Rx position.

\begin{table}[t!]
\centering
\caption{Measured configurations for the effective dimensionality analysis.}
\label{tab:receive_configurations}
\begin{tabular}{llll}
\hline
\textbf{Configuration} & \textbf{Positions} & \textbf{$N$} & \textbf{$A_{\max}$ (mm)} \\
\hline
Coarse HB  & 1--5, 15       & 6  & 500 \\
Multires. HB  & 1--15          & 15 & 500 \\
Coarse FLB & 1--5, 15--20   & 11 & 1000 \\
Multires. FLB & 1--20          & 20 & 1000 \\
Coarse SHC & 1--5, 15, 21--25 & 11 & 707 \\
Multires. SHC & 1--15, 21--25    & 20 & 707 \\
Coarse RHC & 1--5, 15, 26--30 & 11 & 707 \\
Multires. RHC & 1--15, 26--30    & 20 & 707 \\
\hline
\end{tabular}
\vspace{-3mm}
\end{table}

\subsection{Spatial Correlation and Propagation-State Selection}\label{subsec:spatial_correlation}

Let $d=(\phi,\theta)$ denote a measured Rx pointing direction and let $\mathcal{D}$ denote the set of directions included in a particular analysis. For Rx position $m$, the directional PDP samples $P_m(\tau_n,d)$, $n=1,\ldots,N_\tau$, are used to construct three complementary quantities for the spatial analysis. First, the directional PDPs are concatenated into the joint angle-delay vector
\begin{align}
\mathbf{x}^{\mathrm{J}}_m
=
\operatorname{vec}
\left\{
P_m(\tau_n,d):
d\in\mathcal{D},\,
n=1,\ldots,N_\tau
\right\},
\end{align}
which retains both the angular distribution of received power and its delay structure. The directional total power associated with each receive direction is obtained from
\begin{align}
A_m(d)
&=
\sum_{n=1}^{N_\tau}P_m(\tau_n,d),
\end{align}
and $\mathbf{x}^{\mathrm{A}}_m =\left[A_m(d_1),\ldots,A_m(d_{|\mathcal{D}|})\right]^{\mathrm T}$. 

To examine changes in PDP shape within a fixed receive direction, the PDPs at different Rx positions are compared direction by direction. Pairwise similarity is quantified using the Pearson correlation coefficient $\rho(\cdot,\cdot)$. The correlation matrices for the joint angle-delay vectors and total power across receive directions are therefore $[\mathbf{R}_{\mathrm{J}}]_{ij} = \rho(\mathbf{x}^{\mathrm{J}}_i,\mathbf{x}^{\mathrm{J}}_j)$ and $[\mathbf{R}_{\mathrm{A}}]_{ij} = \rho(\mathbf{x}^{\mathrm{A}}_i,\mathbf{x}^{\mathrm{A}}_j)$.

To quantify similarity of the PDP shapes within the same receive direction, let $\mathbf{p}_m(d) = [P_m(\tau_1,d),\ldots,P_m(\tau_{N_\tau},d)]^{\mathrm T}$.
The corresponding correlation matrix is obtained by averaging the correlations over the selected receive directions,
\begin{align}
[\mathbf{R}_{\mathrm{D}}]_{ij} =
\frac{1}{|\mathcal{D}|}
\sum_{d\in\mathcal{D}}
\rho\!\left(\mathbf{p}_i(d),\mathbf{p}_j(d)\right).
\end{align}

To distinguish propagation states, each directional observation is empirically classified using its integrated received power relative to the strongest direction and the fraction of energy contained within the first 3~ns. For position $m$,
\begin{align}
A_m^{\max}
&=
\max_{d\in\mathcal{D}_{\mathrm{all}}}A_m(d),&
L_m(d)
&=
10\log_{10}\frac{A_m^{\max}}{A_m(d)},
\end{align}
where $\mathcal{D}_{\mathrm{all}}$ denotes all 105 measured receive directions, $A_m^{\max}$ is the maximum integrated directional power at position $m$, and $L_m(d)$ is the directional power difference in decibels relative to the strongest direction. The fraction of early energy is
\begin{align}
F_m(d)
=
\frac{
\sum_{\tau_n\leq3\,\mathrm{ns}}P_m(\tau_n,d)
}{
A_m(d)
}.
\end{align}

A directional state is classified as line-of-sight (LoS) when $L_m(d)\leq15$~dB and $F_m(d)\geq0.5$. Otherwise, it is classified as NLoS. For each geometry $g$, the primary dimensionality analysis uses the directions that remain NLoS across all positions of its multiresolution configuration,
\begin{align}
\mathcal{D}^{(g)}_{\mathrm{NLoS}}
=
\left\{
d:
d\text{ is NLoS for all }m\in\mathcal{M}_g
\right\}.
\end{align}

\subsection{Effective Dimensionality and Spatial Sampling}\label{subsec:effective_dimen_deffinitions}

We summarize the collective redundancy of $N$ Rx locations using the eigenvalues $\lambda_1,\ldots,\lambda_N$ of $\mathbf{R}\in\{\mathbf{R}_{\mathrm{J}},\mathbf{R}_{\mathrm{A}},\mathbf{R}_{\mathrm{D}}\}$. For finite, non-constant feature vectors on a common grid, Pearson normalization yields positive semidefinite Gram matrices with unit diagonal and averaging the direction-specific matrices preserves these properties. The effective dimensionality is defined by the participation ratio \cite{muharemovic2008antenna,pirkl2012correlation,delgiudice2021effective},
\begin{align}
N_{\mathrm{eff}}
=
\frac{\left(\sum_{i=1}^{N}\lambda_i\right)^2}
{\sum_{i=1}^{N}\lambda_i^2},
\label{eq:neff}
\end{align}
which ranges from unity for a rank-one matrix to $N$ for $\mathbf{R}=\mathbf{I}_N$.

In (\ref{eq:neff}), $N_{\mathrm{eff}}$ describes redundancy among normalized power patterns without requiring phase coherence across Rx positions, and it is not interpreted as coherent MIMO rank or channel capacity. Adding correlated locations can concentrate the normalized eigenvalue spectrum and reduce $N_{\mathrm{eff}}$, reflecting sampling redundancy without implying the disappearance of physical propagation paths.

For each geometry $g$, the NLoS direction set $\mathcal{D}^{(g)}_{\mathrm{NLoS}}$ is determined from the complete multiresolution configuration, and the delay grid is kept fixed throughout the analysis. This ensures that changes in $N_{\mathrm{eff}}$ actually reflect differences in the selected Rx locations rather than changes in the included receive directions. 

We compare aperture growth at fixed coarse spacing with densification at fixed aperture. To this end, the maximum aperture is defined as 
\begin{align}
A_{\max}(\mathcal{S})=\max_{i,j\in\mathcal{S}}\|\mathbf{r}_i-\mathbf{r}_j\|_2,
\end{align}
and the aperture growth progressively adds coarse positions with 100~mm spacing within each geometry. 

Densification retains the complete coarse configuration and adds $k=0,\dots,9$ positions from Positions~6--14 without changing $A_{\max}$. All $\binom{9}{k}$ subsets are evaluated, and their mean, minimum, and maximum $N_{\mathrm{eff}}$ are recorded. At fixed $k$, variation across subsets measures placement sensitivity at the same location count and aperture, while comparison across $k$ characterizes densification within the measured candidate set.

\section{Results and Discussion}\label{sec:results}

This section first examines the dominant source of spatial variation. The Rx locations are then considered to investigate how physical aperture, local spatial densification, and Rx placement affect the effective dimensionality.

\subsection{Spatial Consistency and Origin of Channel Differentiation}\label{subsec:spatialconsistency}

\begin{figure}[t!]
    \centering
    \includegraphics[width=0.8\linewidth]{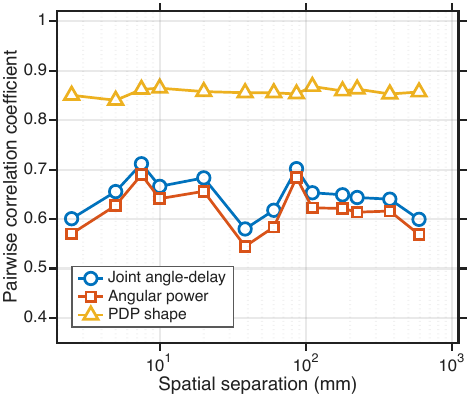}
\caption{Pairwise NLoS spatial correlation versus Rx separation for the joint angle-delay vector, directional power distribution, and PDP shape within the same receive direction.}
    \label{fig:nlos_spatial_consistency}
    \vspace{-3mm}
\end{figure}

Fig.~\ref{fig:nlos_spatial_consistency} compares spatial correlation versus Rx separation for the joint angle-delay vector, total power across receive directions, and PDP shape within the same receive direction under NLoS conditions. Across all measured position pairs, the corresponding mean NLoS correlations are approximately $0.63$, $0.60$, and $0.86$, respectively. Under LoS conditions, the corresponding averages are approximately $0.78$, $0.61$, and $1.00$. Thus, the joint angle-delay correlation follows the correlation of total power across receive directions considerably more closely than the correlation of PDP shape within the same receive direction.

The locally refined measurements also exhibit close agreement between the joint and angular correlations when evaluated over all 105 receive directions. In the configuration with 10 mm spacing, both mean correlations are approximately $0.91$, compared with $0.88$ for the PDP shape within the same receive direction. In the configuration with 2.5 mm spacing, the joint and angular correlations decrease to approximately $0.75$, while the correlation of PDP shape remains approximately $0.87$. This difference should not be attributed solely to the sampling interval because the two configurations cover different locations and spatial extents.

Overall, the results reveal that the observed spatial differentiation is predominantly associated with redistribution of received power among the measured directions rather than with large changes in PDP shape within corresponding directions. The direction-wise PDP-shape correlation is computed on linear power and can therefore be dominated by the strongest delay bins, while remaining less sensitive to variations in weaker multipath components. The ranking of the three metrics is nevertheless consistent across LoS and NLoS states and across all four geometries. The subsequent dimensionality analysis therefore focuses primarily on the joint angle-delay correlation matrix, which retains both angular and delay information.

\subsection{Effective Receive Dimensionality}\label{subsec:effective_dimensionality}

Table~\ref{tab:dimensionality_summary} summarizes the effective dimensionalities of the matched coarse and multiresolution configurations using the geometry-specific NLoS direction sets defined in Section~\ref{sec:methodology}.

\begin{table}[t!]
\centering
\caption{Effective dimensionality using the directions that remain NLoS across all positions of each geometry. Entries report coarse/multiresolution values.}
\label{tab:dimensionality_summary}
\footnotesize
\setlength{\tabcolsep}{3.2pt}
\begin{tabular}{lcccc}
\hline
\textbf{Config.} &
\textbf{$|\mathcal{D}^{(g)}_{\mathrm{NLoS}}|$} &
\textbf{Joint} &
\textbf{Total power} &
\textbf{PDP shape} \\
\hline
HB  & 83 & 1.71/1.86 & 1.78/1.95 & 1.33/1.38 \\
FLB & 83 & 1.95/1.91 & 2.05/2.01 & 1.35/1.39 \\
SHC & 82 & 2.47/2.23 & 2.72/2.45 & 1.36/1.39 \\
RHC & 83 & 1.83/1.92 & 1.93/2.02 & 1.35/1.38 \\
\hline
\end{tabular}
\vspace{-3mm}
\end{table}

The response to adding dense samples within a fixed aperture is strongly geometry dependent. The joint angle-delay $N_{\mathrm{eff}}$ increases for HB and RHC, changes only slightly for FLB, and decreases for SHC. Thus, adding the same nine dense measured locations does not produce a uniform increase in effective dimensionality.

The dimensionality based on total power across receive directions closely follows the joint angle-delay result across all four geometries, whereas the dimensionality based on PDP shape within the same receive direction remains within the narrower range of approximately $1.33$--$1.39$. This agrees with the pairwise analysis in Section~\ref{subsec:spatialconsistency} and supports that the collective spatial differentiation is predominantly associated with redistribution of received power across directions. Because $N_{\mathrm{eff}}$ is based on the participation ratio, adding highly correlated locations can either increase or decrease it depending on how the added measurements alter the distribution of eigenvalues of the correlation matrix. A decrease therefore does not imply loss of physical propagation paths.

\subsection{Physical Aperture Versus Local Spatial Densification}\label{subsec:aperture_results}

\begin{figure}[t!]
    \centering
    \includegraphics[width=0.8\linewidth]{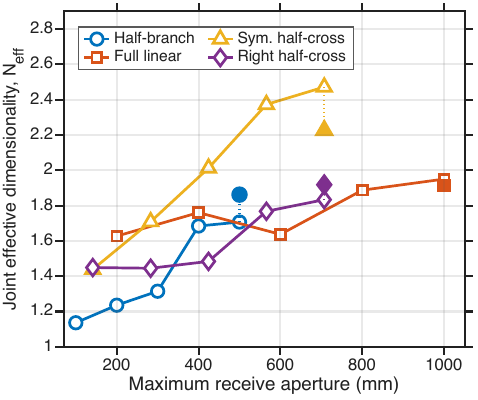}
    \caption{Joint angle-delay $N_{\mathrm{eff}}$ versus maximum receive aperture using the directions that remain NLoS across all positions of each geometry. Open markers: coarse, filled markers: full multiresolution, dotted segments: Effect of adding dense samples within a fixed aperture.}
    \label{fig:aperture_densification_neff}
    \vspace{-3mm}
\end{figure}

Fig.~\ref{fig:aperture_densification_neff} shows the joint angle-delay effective dimensionality as the coarse receive aperture is progressively increased by approximately 100~mm. The open markers denote coarse configurations, while the filled terminal markers denote the corresponding full multiresolution configurations after adding all nine dense positions at the final coarse aperture.

Increasing the coarse aperture generally increases the effective dimensionality, although the evolution is geometry dependent and can be non-monotonic. HB increases from $1.14$ at 100~mm to $1.71$ at 500~mm, FLB from $1.63$ at 200~mm to $1.95$ at 1000~mm, SHC from $1.44$ at around 141~mm to $2.47$ at 707~mm, and RHC from $1.45$ to $1.83$ over the same aperture range. The contrast between SHC and RHC is particularly informative: both contain 11 coarse positions and have the same maximum aperture of around 707~mm, yet their joint dimensionalities are $2.47$ and $1.83$, respectively. These values are obtained using the NLoS direction set defined separately for each geometry, where the selected directions remain NLoS across all positions of that geometry. Since the SHC and RHC direction sets differ slightly, an additional comparison was performed using the same NLoS directions for both geometries. The contrast remains, with joint dimensionalities of approximately $2.47$ and $1.84$, respectively. The persistence
of the difference under the same NLoS direction set shows that Rx placement within the measured propagation environment affects the collective redundancy even when maximum aperture and the number of locations are matched. 

Local spatial densification is also geometry dependent: adding the same nine dense positions increases $N_{\mathrm{eff}}$ from $1.71$ to $1.86$ for HB and from $1.83$ to $1.92$ for RHC, produces a small decrease from $1.95$ to $1.91$ for FLB, and decreases it from $2.47$ to $2.23$ for SHC. These results show that physical aperture growth and local spatial densification affect the redundancy among the measured receive locations differently.

\subsection{Sensitivity to Rx Placement and Geometry}\label{subsec:placement_results}

\begin{figure}[t!]
    \centering
    \includegraphics[width=0.8\linewidth]{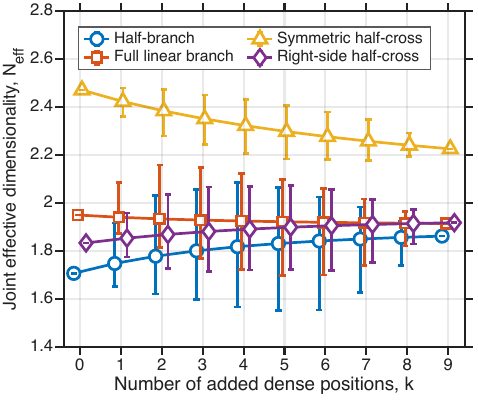}
    \caption{Joint angle-delay $N_{\mathrm{eff}}$ versus the number of added dense positions, retaining all coarse positions and the geometry-specific fixed NLoS direction set. Markers: Mean over all subsets, vertical bars: minimum-maximum range.}
    \label{fig:placement_sensitivity_neff}
    \vspace{-3mm}
\end{figure}

To distinguish the effect of the number of added locations from that of their placement, all $2^9=512$ subsets of the nine dense measured positions are evaluated for each geometry, retaining all coarse positions and the geometry-specific NLoS direction set. Fig.~\ref{fig:placement_sensitivity_neff} shows the resulting joint angle-delay dimensionality for $k=0,\ldots,9$ added positions. For each $k$, the marker denotes the mean over all $\binom{9}{k}$ subsets, while the vertical bars span the exact minimum-to-maximum range. At $k=0$ and $k=9$, only one subset is possible, corresponding to the coarse and full multiresolution configurations, respectively. The range therefore collapses to zero, and no vertical bar is visible at either endpoint. 

The effect of spatial placement is evident even when the number of added positions is fixed. The largest difference between the best and worst subsets is observed for HB with four added positions, for which $N_{\mathrm{eff}}$ ranges from $1.57$ to $2.08$, corresponding to a spread of approximately $0.51$, with the maximum approximately $0.37$ above the coarse baseline. For FLB, the coarse configuration has $N_{\mathrm{eff}}=1.95$, while the best subset containing two added positions reaches approximately $2.16$, even though adding all nine dense positions reduces the dimensionality to $1.91$. In contrast, SHC begins from $N_{\mathrm{eff}}=2.47$, its best single-position addition produces only a marginal increase, and for three or more added positions even the best subset remains below the coarse baseline. For RHC, the highest value is approximately $2.07$ with five added positions, compared with $1.92$ when all nine are included. 

These results show that increasing the number of receive samples does not uniquely determine the effective dimensionality. The contribution of an added location depends on how complementary its joint angle-delay vector is to those of the locations already included in the configuration. Consequently, dense spatial sampling can either increase or decrease $N_{\mathrm{eff}}$ depending on the spatial placement of the added measurements.


\section{Conclusion}\label{sec:conclusion}

This work investigated how physical receive aperture, local spatial densification down to near wavelength separation (2.5~mm), and receive geometry affect effective receive dimensionality using multiresolution indoor sub-THz measurements around 140~GHz. The joint angle-delay behavior was found to follow variation in directional power distribution much more closely than variation in PDP shape within the same receive direction, indicating that the observed spatial differentiation is predominantly associated with redistribution of received power across directions. With the NLoS direction set fixed within each geometry, increasing the physical receive aperture generally increases $N_{\mathrm{eff}}$ in the measured configurations, whereas local spatial densification can either increase or decrease it, depending on the receive geometry. Exact evaluation of all subsets of the nine dense measured positions further showed that selected subsets can yield larger $N_{\mathrm{eff}}$ than the complete dense configuration. 

Our results show that physical aperture, receive geometry, and spatial placement jointly influence the collective redundancy of the sampled directional PDPs within the propagation environment, while the number of measured Rx locations alone is not a sufficient indicator of statistically distinct channel observations. Accordingly, the proposed analysis can support the comparison of Rx layouts and spatial sampling strategies and provide an additional validation target for spatially consistent channel models.

\section*{Acknowledgment}

This work has been supported by the Research Council of Finland under the project ``Dynamic Wavefront Control for Terahertz 6G Cellular Systems" (DWC) and by the U.S. National Science Foundation under awards CNS-2225590 and 2332721.

\balance
\bibliographystyle{IEEEtran}
\bibliography{reference}

@book{molisch2012wireless,
  title={Wireless communications},
  author={Molisch, Andreas F},
  year={2012},
  publisher={John Wiley \& Sons}
}

@article{moltchanov20256g,
  title={{{6G} Communications in the Terahertz Band: The Impact of Near-Field Dynamics Under User Micromobility}},
  author={Moltchanov, Dmitri and Chukhno, Olga and Chukhno, Nadezhda and Molinaro, Antonella},
  journal={IEEE Open J. Commun. Soc.},
  year={2025},
  publisher={IEEE}
}

@article{serghiou2022terahertz,
  title={Terahertz channel propagation phenomena, measurement techniques and modeling for {6G} wireless communication applications: A survey, open challenges and future research directions},
  author={Serghiou, Demos and Khalily, Mohsen and Brown, Tim WC and Tafazolli, Rahim},
  journal={IEEE Commun. Surveys Tuts.},
  volume={24},
  number={4},
  pages={1957--1996},
  year={2022},
  publisher={IEEE}
}

@article{cheng2020thz,
  title={{THz} cluster-based modeling and propagation characterization in a data center environment},
  author={Cheng, Chia-Lin and Sangodoyin, Seun and Zaji{\'c}, Alenka},
  journal={IEEE Access},
  volume={8},
  pages={56544--56558},
  year={2020},
  publisher={IEEE}
}

@techreport{3gpp_los,
	Author = {{3GPP}},
	Month = {July},
	Title = {Study on channel model for frequencies from 0.5 to 100 {GH}z ({R}elease 14)},
	Type = {{3GPP TR 38.901 V14.1.1}},
	Year = {2017}}

@BOOK{3,
  AUTHOR =       "Abramowitz, M. and Stegun, I.",
  editor =       "",
  TITLE =        "Handbook of Mathematical Functions with Formulas, Graphs, and Mathematical Tables",
  PUBLISHER =    "Dover",
  YEAR =         "1965",
  volume =       "",
  number =       "",
  series =       "",
  address =      "",
  edition =      "",
  month =        "",
  note =         "",
  isbn =         "",
  price =        "",
  source =       ""
}

@Article{1,
  author    = {Moltchanov, D.},
  title     = {Distance distributions in random networks},
  journal   = {{E}lsevier {A}d {H}oc {N}etworks},
  volume    = {10},
  number    = {6},
  pages     = {1146--1166},
  month     = {Aug.},
  year      = {2012},
}

@article{han_2022_THz,
  author = {Han, Chong and Wang, Yiqin and Li, Yuanbo and Chen, Yi and Abbasi, Naveed A. and K\"urner, Thomas and F. Molisch, Andreas},
  pages = {1670-1707},
  title = {Terahertz Wireless Channels: A Holistic Survey on Measurement, Modeling, and Analysis},
  doi = {10.1109/comst.2022.3182539},
  urldate = {2022-08-29},
  volume = {24},
  year = {2022},
  journal = {IEEE Commun. Surveys Tuts.}
}

@INPROCEEDINGS{ju_2021_140,
  author={Ju, Shihao and Rappaport, Theodore S.},
  booktitle={Proc. IEEE ICC 2021}, 
  title={140 {GHz} Urban Microcell Propagation Measurements for Spatial Consistency Modeling}, 
  year={2021},
  month = {June},
  volume={},
  number={},
  pages={},
  doi={10.1109/ICC42927.2021.9500677}}

@article{chen_2023,
  author = {Chen, Yi and Han, Chong and Yu, Ziming and Wang, Guangjian},
  month = {},
  pages = {6518-6532},
  publisher = {Institute of Electrical and Electronics Engineers},
  title = {Channel Measurement, Characterization, and Modeling for Terahertz Indoor Communications Above 200 {GHz}},
  doi = {10.1109/twc.2023.3333222},
  urldate = {2025-08-10},
  volume = {23},
  year = {2023},
  journal = {IEEE Trans. Wireless Commun.}
}

@inproceedings{sen2022terahertz,
  title={Terahertz communications can work in rain and snow: Impact of adverse weather conditions on channels at 140 {GHz}},
  pages={},
  month = {October},
  author={Sen, Priyangshu and Hall, Jacob and Polese, Michele and Petrov, Vitaly and Bodet, Duschia and Restuccia, Francesco and Melodia, Tommaso and Jornet, Josep M},
  booktitle={Proc. of the 6th ACM Workshop on Millimeter-Wave and Terahertz Networks and Sensing Systems},
  year={2022}
}

@inproceedings{amininasab2026spatial,
  title={On the Spatial Consistency of Sub-Terahertz Channel Characteristics for Beyond-{6G} Systems},
  author={Amininasab, Hossein and Farooqui, Huda and Moltchanov, Dmitri and Andreev, Sergey and Polese, Michele and Valkama, Mikko and Jornet, Josep M},
  booktitle={Proc. IEEE VTC2026-Spring},
  year={2026}
}

@ARTICLE{wang2025edof,
  author={Wang, Zhe and Zhang, Jiayi and Yi, Wenhui and Xiao, Huahua and Du, Hongyang and Niyato, Dusit and Ai, Bo and Ng, Derrick Wing Kwan},
  journal={IEEE Trans. Wireless Commun.}, 
  title={Analytical Framework for Effective Degrees of Freedom in Near-Field {XL-MIMO}}, 
  year={2025},
  volume={24},
  number={4},
  pages={3465-3482}
  }

@ARTICLE{lyu2025large,
  author={Lyu, Yejian and Yuan, Zhiqiang and Zhang, Peize and Huang, Zeyu and Kyösti, Pekka and Fan, Wei},
  journal={IEEE Trans. Antennas and Propag.}, 
  title={Large Virtual Antenna Array-Based Empirical Channel Characterization for Sub-{THz} Indoor Hall Scenarios}, 
  year={2025},
  volume={73},
  number={4},
  pages={2000-2011}
  }

@ARTICLE{hamza2025edof,
  author={Hamza, Abubakar and Ying, Zhinong and Pedersen, Gert Frølund and Zhang, Shuai},
  journal={IEEE Antennas and Wireless Propag. Lett.}, 
  title={Spatial Multiplexing Characterization With Effective Degrees of Freedom Metrics for Near-Field {MIMO} Systems}, 
  year={2025},
  volume={24},
  number={10},
  pages={3326-3330}
  }

@ARTICLE{li2022virtual,
  author={Li, Mengting and Zhang, Fengchun and Ji, Yilin and Fan, Wei},
  journal={IEEE Trans. Antennas and Propag.}, 
  title={Virtual Antenna Array With Directional Antennas for Millimeter-Wave Channel Characterization}, 
  year={2022},
  volume={70},
  number={8},
  pages={6992-7003}
  }

@article{muharemovic2008antenna,
  author  = {Muharemovic, Tarik and Sabharwal, Ashutosh and Aazhang, Behnaam},
  title   = {Antenna Packing in Low-Power Systems: Communication Limits and Array Design},
  journal = {IEEE Trans. Inf. Theory},
  year    = {2008},
  volume  = {54},
  number  = {1},
  pages   = {429--440},
  month   = jan,
  doi     = {10.1109/TIT.2007.911175}
}

@article{pirkl2012correlation,
  author  = {Pirkl, Ryan J. and Remley, Kate A. and Lotb{\"a}ck Patan{\'e}, Christian S.},
  title   = {Reverberation Chamber Measurement Correlation},
  journal = {IEEE Trans. Electromag. Compat.},
  year    = {2012},
  volume  = {54},
  number  = {3},
  pages   = {533--545},
  month   = jun,
  doi     = {10.1109/TEMC.2011.2166964}
}

@article{delgiudice2021effective,
  author  = {Del Giudice, Marco},
  title   = {Effective Dimensionality: A Tutorial},
  journal = {Multivariate Behavioral Research},
  year    = {2021},
  volume  = {56},
  number  = {3},
  pages   = {527--542},
  doi     = {10.1080/00273171.2020.1743631}
}

\end{document}